\documentclass[runningheads]{llncs}

\usepackage{enumitem}
\usepackage[utf8]{inputenc}
\usepackage[T1]{fontenc}
\usepackage{hyperref}
\usepackage{booktabs}
\usepackage{multirow}
\usepackage{soul}
\usepackage{tabularx}
\usepackage{tikz}
\usepackage{bm}
\usepackage{minted}
\usepackage{subcaption}
\usepackage[artemisia]{textgreek}
\usetikzlibrary{positioning, shapes, arrows.meta}
\usepackage{siunitx}
\hypersetup{
    colorlinks=true,
    linkcolor=blue,
    filecolor=magenta,
    citecolor=blue,
    urlcolor=blue
}

\def\checkmark{\tikz\fill[scale=0.4](0,.35) -- (.25,0) -- (0.8,.7) -- (.25,.10) -- cycle;}

\newcommand{\libraryname}{\textkappa Prof}
\newcommand{\cpp}[1]{\mintinline{C++}|#1|}
\newcommand{\bash}[1]{\mintinline{bash}|#1|}

\begin{document}

\title{\libraryname{}: A Lightweight, Fast Microkernel Benchmarking Library with Systematic Overhead Assessment}

\titlerunning{\libraryname{}}

\author{Prateek Chawla\inst{1}\orcidID{0000-0001-8895-2791} %
        \and Stepan Nassyr\inst{1}\orcidID{0000-0002-0035-244X} %
        \and Daniel Seibel\inst{1}\orcidID{0000-0003-3833-2089} %
        \and Jayesh Badwaik\inst{1}\orcidID{0000-0002-5252-8179} %
        \and Kaveh Haghighi Mood\inst{1}\orcidID{0000-0002-8578-4961} %
        \and Andreas Herten\inst{1}\orcidID{0000-0002-7150-2505}  %
        }

\authorrunning{P. Chawla et al.}

\institute{\textit{J\"ulich Supercomputing Centre} - \textit{Forschungszentrum J\"ulich GmbH}, J\"ulich, Germany}

\maketitle

\begin{abstract}

    We introduce \libraryname{}, a lightweight benchmarking library for precise microkernel performance evaluation across architectures, particularly RISC-V. It provides instrumentation of code regions, and abstracts hardware performance counters via a minimal API, eliminating the dependence of kernel developers on vendor-specific nomenclature and IDs. Designed for minimal overhead, \libraryname{} embeds easily, even in restrictive environments such as software emulators, and supports cache-resident working sets for isolated core characterization without memory subsystem variability. \libraryname{} thus, allows developers to achieve rapid prototyping and optimization in hardware-software co-design scenarios using precise performance feedback in the early chip-design and implementation phase. We validate \libraryname{} as an essential tool for the evolving ecosystem by showcasing systematic evaluations across established and emerging architectures, with our RISC-V case studies achieving sub-\qty{1}{\percent} overhead on GEMM workloads.

\end{abstract}


\newlist{enum}{enumerate}{10}
\setlist[enum]{label*=(\alph*)}

\section{Introduction}
Microkernels are a critical component of modern high-performance library design, and are often the target of hardware-specific optimization. The design of microkernels must, for example, optimize for properties such as data locality and exploit instruction-level parallelism in order to enhance computational efficiency and reduce memory overhead. It is then of critical importance to be able to benchmark microkernels during development in order to characterize and quantify performance across various hardware implementations and identify performance bottlenecks and edge cases. Benchmarking libraries must  strike a delicate balance between comprehensive coverage and speed while maintaining a lightweight implementation so that the benchmarking overhead does not impact the performance measurement.

In this work, we present \libraryname{}, a low-overhead, cross-architecture  profiling library to enable performance benchmarking for microkernels. In order to maintain low overhead while remaining performant, \libraryname{} attempts to use every available register in the hardware Performance Monitoring Unit (PMU)  to profile the kernel. The library supports instrumentation over code regions, and customization over various hardware by way of supplying platform-specific event IDs supplied by hardware vendors. It also features a flexible API and initialization interface, which obviates the need for recompiling benchmark harnesses for targeting different event groups. Using dynamic linker features, \libraryname{} optionally enables \emph{a-posteriori} profiling, allowing on-demand assessment in production settings. To ensure \libraryname{}'s reliable and minimal overhead, we show a systematic overhead assessment and analysis over a variety of kernels, and demonstrate the low overhead of \libraryname{} for multiple computer architectures.

Ultimately, this tooling is designed to support the DARE project~\cite{dare2025} in its mission to build a sovereign European supercomputing ecosystem for HPC and AI using RISC-V-based processors. By enabling efficient performance profiling across diverse hardware architectures, \libraryname{} supports DARE's software-hardware co-design approach, driving optimization of next-generation European computing systems.

The paper is organized as follows. \hyperref[sec:prev-work]{Section~\ref*{sec:prev-work}} mentions notable previous work and motivates the need for \libraryname{}. Further, \autoref{sec:features} discusses the salient features of the presented library and the design decisions made for its performance. This section also discusses the API, configuration, and overhead costs. We present a study on the profiling overhead induced by \libraryname{} in \autoref{sec:overhead}, and show results obtained upon profiling various kernels, discussing the profiling overhead across multiple architectures in \autoref{sec:architecture}. Finally, we conclude in \autoref{sec:conclusion}.

\section{Previous work \label{sec:prev-work}}

Microkernel performance measurement requires low-latency tools which support code region profiling, are lightweight, have quick turnaround times, and favor omitting external analysis tools for the generated data. In addition, they must not require more execution permissions than that of the code being profiled (\textit{i.e.,} they must operate at the same privilege level as the executable being profiled), and they must also have minimal instrumentation overhead. In case of small microkernels, the overhead must be verifiable and show constancy for a specific microkernel. A number of benchmarking tools exist in the community, for example Extrae~\cite{extrae}, PAPI~\cite{barry2021}, Kerncraft~\cite{hammer2017}, or Google Benchmark~\cite{benchmark}, but all only satisfy a subset of these properties -- see \autoref{tab:feature-matrix}. Extrae is a dynamic instrumentation package for compiled programs and generates traces which can be analyzed with the Paraver~\cite{paraver} performance visualization tool. Using Extrae for microkernel profiling introduces a non-negligible instrumentation overhead and is highly likely to skew benchmark results. Additionally, the abundance of data can make it harder to quickly spot patterns and thus identify bottlenecks or make clear conclusions about performance. The PAPI counter analysis tools~\cite{barry2021} also present similar applicability challenges \cite{banchelli2026}. On Linux platforms, PAPI wraps \texttt{perf\textunderscore event}, but uses its own instrumentation, which introduces extra overhead~\cite{banchelli2026,madronal2018}. Kerncraft supports analytical modeling of kernels, however, it only supports Intel architectures, and cannot be used to profile microkernel performance. Google Benchmark cannot be used to profile regions of code. It wraps the \texttt{libpfm4} library to access hardware counters, which also functions like a wrapper to \texttt{perf\textunderscore event}, albeit with a larger feature set, and more instrumentation overhead. Other libraries such as LIKWID~\cite{rohl2017}, also support profiling of code regions via a Marker API, however, it relies on the \texttt{/dev/msr} interface of the Linux kernel. In order to read performance counters (at least on x86 architectures), it uses the \texttt{rdpmc} interface. Access to this interface is exclusively available via \texttt{perf\textunderscore event} without kernel patching. In case of experimental platforms, it is possible to use the libraries listed above by patching hardware event codes into the library code. This can necessitate recompilation in case hardware codes change during development.

There is thus a compelling argument in favor of a lightweight library which supports instrumentation over regions of code, and can be orchestrated with verifiable, minimal overhead. This is the driving motivation towards the development of \libraryname{} - to be a specific-purpose benchmarking library for microkernels, while being able to transparently use events already built into \texttt{perf\textunderscore event}, or specify hardware-specific event IDs for counter registers if needed. This is particularly advantageous when prototyping bespoke (micro)kernels on experimental hardware or Software-Development Vehicles (SDVs), which is the context in which we develop \libraryname{}. A feature matrix showing the overlap between \libraryname{} and other tools described above is shown in \autoref{tab:feature-matrix}.

\section{\libraryname{} Design Features \label{sec:features}}

\autoref{tab:feature-matrix} illustrates the functional gap that \libraryname{} is designed to address. The driving design targets of the library are compatibility with modern C++, a flexible API, hardware counter access without privilege escalation, focused functionality, minimal setup/teardown time, and easy, sustainable accessibility. Also, it should introduce reproducible and minimal overhead to the analysis. \libraryname{} is able to achieve sub-1\% slowdowns when running tests on a variety of real world kernels (see \autoref{sec:example-kernels}). Due to its simple API, instrumentation can be added to code with minimal changes. \libraryname{} loads its configuration at runtime, so instrumentation calls can be left as no-ops in development builds. At runtime, the compiled library can be loaded on demand to bind the function stubs to the measurement hooks. This ensures that recompilation of the library is not needed when testing microkernels, and shipping instrumented code does not cause performance penalties. The size of the compiled (shared) library is small ($<\qty{200}{\kilo\byte}$), which is small enough to not cause too much TLB pressure in experimental boards by avoiding expensive page-table setups. \libraryname{} also supports a flexible interface, allowing configuration at both instrumentation-compile-time and run-time via environment variables. This is of special importance when instrumenting unfinished prototypes or through containers.

In the rest of this section, we highlight the most important design choices of the library.

\begin{table}[!h]
    \small
    \begin{tabularx}{\textwidth}{@{\quad}>{\raggedright\arraybackslash}Xcccccc@{}}
        \toprule
        {}                                 & \multicolumn{6}{c}{\textbf{Library}}                                                            {}           \\ 
        \textbf{Feature}                   & \libraryname{}                       & Extrae     & PAPI       & Kerncraft & \begin{tabular}[c]{@{}c@{}}Google\\Benchmark\end{tabular} & LIKWID     \\ \midrule
        Code region profiling              & \checkmark                           & \checkmark & \checkmark & $\times$  & $\times$         & \checkmark \\
        No extra analysis library needed   & \checkmark                           & $\times$   & \checkmark & $\times$  & \checkmark       & \checkmark \\
        Instrumentation overhead           & Low                              & Medium     & Medium      & N.A.      & High             & Low        \\
        Hardware event ID support          & \checkmark                           & \checkmark & \checkmark & $\times$  & $\times$         & $\times$   \\
        RISC-V support           & \checkmark                                  & \checkmark*       & \checkmark*       & $\times$     & $\times$              & $\times$      \\
        No Kernel-level permissions needed & \checkmark                           & \checkmark & \checkmark & $\times$  & $\times$         & $\times$   \\
        \bottomrule
    \end{tabularx}
    \caption{Feature matrix. *: Depends on a fork of PAPI which has not been merged upstream \cite{papi_riscv2023,domingos2023}.
    \label{tab:feature-matrix}}
\end{table}

\subsection{API Design}
\label{sec:usinglib}

\libraryname{} features a simple API, geared towards providing important information, while also being configurable. In order to maintain clarity about code structure, every component of \libraryname{} is offered access via the \cpp{KProf} namespace. The API consists of two classes, \texttt{KProfCounter}, which describes a single counter, and \texttt{KProfEvent}, which wraps a group of counters. The base \texttt{KProfCounter} class is designed to be a minimal container which provides the ability to interact with its data, containing only set and retrieve functionality for counter names and values. This provides a reasonably complete, yet minimal API for accessing counter data from generated reports.

The class \texttt{KProfEvent} can be initialized in multiple ways, including both compile-time and run-time methods (see \autoref{sec:lib-structure}). The core functionality of \libraryname{} is encompassed by the capacity to initiate and terminate profiling sessions, and providing access to the data gathered. The minimalistic approach to the API provides a single function for each purpose. These functions abstract away the responsibility from the user to reset relevant registers, and the relevant syscalls to start/stop counts and to retrieve data from the registers. Similarly, a single function provides access to all gathered data. \libraryname{} is also designed for seamless integration with automated benchmarking frameworks such as JUBE \cite{breuer2024,luhrssebastian2016} by allowing output in a systematic manner. Additionally, helper functions to access data from individual counters are also provided.

\libraryname{} has a finite overhead, which is measurable and easily subtracted out. This overhead is mitigated by subtracting the raw performance counts of an empty code block. This results in accurate count of instructions, however this does not work in case of measures such as L1 cache misses, as they can be affected by factors such as core-state overheads, which are outside the control of the operating system. In general, this technique will work for counters whose values are completely software-determined. It cannot be known \emph{a priori} which counter is requested by the user, and hence this option is kept off by default.

The \libraryname{} API is intentionally kept minimal, yet expressive enough that any (and all) contained data is easily accessible. Any counters required can be accessed via the getters of \cpp{KProfCounter}. Data from \libraryname{} is designed for export in CSV format. This choice was motivated by its human-readability and extensive compatiblity with analysis software. This facilitates detailed analysis with specialized tools, also allowing basic interpretation by users examining raw output.

The source code for \libraryname{}, along with an optional demonstration code, may be found \href{https://github.com/FZJ-JSC/KappaProf}{online}\footnote{https://github.com/FZJ-JSC/KappaProf}.

\subsection{Counter Specification
    \label{sec:lib-structure}}

The library allows for three methods to specify counter configuration, summarized as follows:
\begin{description}
     \item[Compile-Time] Hard-coding location of configuration files containing counter information when the object is initialized in the harness.
     \item[Run-Time, File] Using an environment variable to specify a configuration file to be loaded. In this case, the user must set the environment variable \bash{KPROF_COUNTER_FILE} to point to the path of the configuration file to be loaded at runtime.
     \item[Run-Time, Direct] Using an environment variable to specify a counter configuration without the need for a file. This is done by setting  \bash{KPROF_COUNTER_CONF}. The configuration format is described later in this section.
\end{description}

In case the library cannot find a list of counters, it defaults to a base set of hardware, cache, and software counters. A full list can be found in \autoref{tab:default-counters}.

\begin{table}[h]
    \centering
    \begin{minipage}{0.48\textwidth}
        \centering
        \begin{tabular}{cc}
        \textbf{Event} & \textbf{Category}\\
         HW Instructions   & Hardware\\
         CPU-cycles        & Hardware\\
         Branch Instructions & Hardware\\
         Branch Misses     & Hardware\\
         Bus Cycles        & Hardware\\
         Stalled cycles (frontend)    & Hardware\\
         Stalled cycles (backend)     & Hardware\\
         L1(D) read miss     & Cache\\
         L1(D) write miss    & Cache\\
         L1(D) read access   & Cache\\
        \end{tabular}
    \end{minipage}
    \begin{minipage}{0.48\textwidth}
        \centering
        \begin{tabular}{cc}
        \textbf{Event} & \textbf{Category}\\
         L1(D) write access  & Cache\\
         LLC read miss     & Cache\\
         LLC write miss    & Cache\\
         LLC read access   & Cache\\
         LLC write access  & Cache\\
         Pagefaults (total)  & Software\\
         Pagefaults (major)    & Software\\
         Pagefaults (minor)    & Software\\
         Alignment faults  & Software\\
         CPU migrations    & Software\\
        \end{tabular}
    \end{minipage}
    \caption{Default events reported by \libraryname{} when it is initialized without a configuration list (compile-/run-time). The set of all counters listed here cannot fit inside the PMU registers of many CPUs, so they are loaded in one-by-one and the counts are multiplexed.}
    \label{tab:default-counters}
\end{table}
In order to profile a particular event, a PMU register is set to an event ID (typically found as hex codes in hardware documentation - see \cite[Chapter~21]{intel2025}, for example). The control bit is set to begin counting, and a stop bit is used to halt the count, enabling one to read the count by accessing the relevant bits in the register. Modern CPUs typically have 4-7 PMU registers, and can profile many events as a \emph{group}. Each group is loaded onto the PMU at once, and it is possible for the counts to be read for the whole group concurrently. In the event that the PMU is overcommitted, \textit{i.e.}, too many events (or groups) are requested, these groups are multiplexed. A separate counter is set to track the duration when the event was actively being monitored, and the total time that the session was run. This is then used to estimate the returned counts via scaling. This is reasonably accurate for large kernels, however, for short sets of instructions (such as microkernels), this can result in inaccuracies and must be avoided.

\libraryname{} minimizes unnecessary setup/teardown events by attempting to use multiple counters as a group so they can be concurrently controlled with a single system call to read data from the PMU. This ensures that (a) data gathered from these counters is compatible, i.e. all counters measured the same events for the same instructions, and (b) the optimal number of runs are performed per invocation of the library object. Greater control over event grouping can be attained by assigning counters to distinct scopes and employing different counters across different groups. This is exemplified in the following code snippet from a typical harness, measuring counters of a simple example function, \cpp{sum()}.

\begin{minted}[autogobble]{C++}
  {
    KProfEvent monitor("hwgroup.csv");
    sum(monitor);
    auto report = monitor.GetReport(true);
    monitor.PrintReport(report);
  }
  {
    KProfEvent monitor("cachegroup.csv");
    sum(monitor);
    auto report = monitor.GetReport(true);
    monitor.PrintReport(report);
  }
\end{minted}

The objects of \texttt{KProfEvent} are put into different scopes to ensure that the objects are destroyed and all file descriptors from one benchmarking run are closed before another is created. The ideal size and configuration of the testing harness for a group depends on the constituent events and the target machine. In case one attempts to open more than one group at the same time, \libraryname{} will still attempt to create groups of events, however, multiple groups will be scheduled onto the PMU registers one after the other, which can introduce error due to multiplexing. It is highly recommended to use the test harness to check for the maximum number of events of the same type that can be scheduled, or consult the data sheets supplied by the hardware vendor. \libraryname{} warns the user at runtime if the selected configuration will lead to multiplexing. The configuration information is read and parsed at runtime, so recompilation during tests of event grouping is not necessary.

\subsubsection{Compile-time configuration}

In the interests of accuracy of benchmarking, it is recommended to supply a configuration file either during initialization containing the information of required counters or use environment variables to specify the file or the counters themselves. The configuration file can be specified in the harness by passing a string argument containing the full path to the configuration file at initialization. The configuration is expected to contain three comma separated values specifying a label, the counter type, and the counter specification, in that order. As an example, a counter querying the number of instructions executed by hardware may be specified as
\begin{minted}[autogobble]{text}
    HW-instructions,PERF_TYPE_HARDWARE,PERF_COUNT_HW_INSTRUCTIONS
\end{minted}
In case one requires to use counters for which event codes are made available by the hardware vendor, one can specify the event codes (in either decimal or hex) in place of the counter specification, with the counter type set to \texttt{PERF\_TYPE\_RAW}. This is useful for experimental hardware where specific counters are required to be tested, such as (instruction-accurate) SDVs, (provided the simulation backend is able to provide the requested counters), facilitating the testing and prototyping of the counters themselves as part of the chip development process. This is also one of the primary motivations behind this library, to enable profiling and benchmarking on novel architectures.

\subsubsection{Run-time configuration}

In case one wishes to use environment variables to select counters, the \bash{KPROF_COUNTER_FILE} environment variable must point to the path of the configuration file containing the counters. Alternatively, the one may specify the desired counters by setting \bash{KPROF_COUNTER_CONF} in the format \texttt{label,TYPE:VAL}, with values separated by a semicolon. \texttt{label} is a string that labels the counter; \texttt{TYPE} is a character that specifies the type of the counter (\texttt{`H', `S', `C'} or \texttt{`R'}, for Hardware, Software, Cache, and Raw, respectively); \texttt{VAL} is the name of the counter to be recorded, or a hexadecimal event ID (only with type set to \texttt{R}). In case multiple methods of initialization are defined, the compile-time path is assigned the highest priority, followed by the values of \bash{KPROF_COUNTER_FILE} and \bash{KPROF_COUNTER_CONF}, respectively.

The user is given access to the data via a getter function, which accepts the counter name as the argument. A quick-reference report may be printed to the stdout with the \texttt{PrintReport()} function (useful when automating benchmarks). The full report can be accessed with the \texttt{GetReport()} function, which takes one optional argument to specify whether \libraryname{} should remove its own measurements from the raw data. This is accomplished by adding an extra calibration run after the profiling of the code region is completed and subtracting the results from the original.

\subsection{Overhead and Adoption Costs}

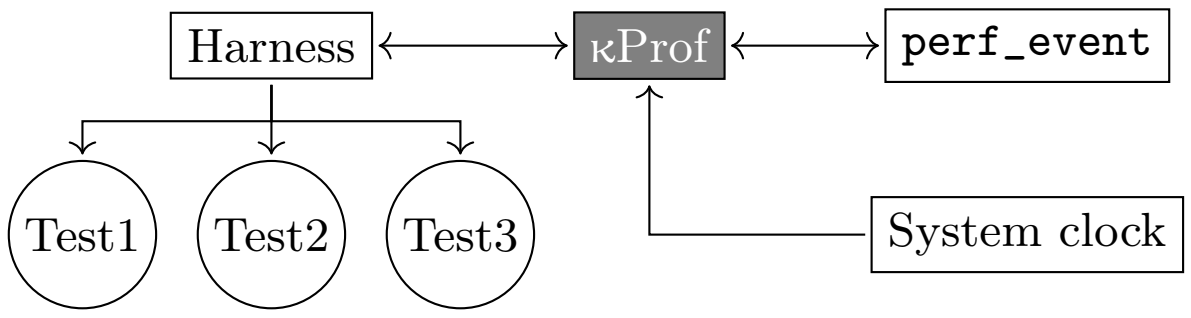
\begin{figure}
    \centering
    \begin{tikzpicture}[node distance=1.25cm, auto, shorten <=1pt, shorten >=1pt]

        \node (n1) [draw, rectangle] {\texttt{perf\_event}};
        \node (n2) [draw, fill=gray, text=white, rectangle, left of=n1,xshift=-1.25cm] {\libraryname{}};
        \node (n3) [draw, rectangle, left of=n2,xshift=-1.25cm] {Harness};
        \begin{scope}[inner sep=2pt]
        \node (n4) [draw, circle, below of=n3, xshift=-1.25cm] {Test1};
        \node (n5) [draw, circle, right of=n4, xshift=0cm] {Test2};
        \node (n6) [draw, circle, right of=n5, xshift=0cm] {Test3};
        \end{scope}
        \node (n7) [draw, rectangle, below of=n1] {System clock};

        \draw[<->] (n1) -- (n2);
        \draw[<->] (n2) -- (n3);
        \draw[->] (n3) -- ++(0,-0.5) -| (n4);
        \draw[->] (n3) -- ++(0,-0.5) -| (n5);
        \draw[->] (n3) -- ++(0,-0.5) -| (n6);
        \draw[<-] (n2) -- ++(0,-0.5) -| ++(0,0) |- (n7.west);

    \end{tikzpicture}
    \captionof{figure}{Positioning of \libraryname{} in the data flow of a standard benchmarking apparatus. The benchmarking \emph{Harness} orchestrates execution of the individual \emph{Test}s.
        \label{fig:bench-diagram} }
\end{figure}

At its core, \libraryname{} creates its functionality from \texttt{perf\textunderscore event}, adding extensibility and configurability. In terms of memory, the entire shared library occupies about \qty{200}{\kilo\byte} on disk, \qty{1}{\mega\byte} if compiled into a static library. In terms of actual usage, the demo executable compiled both with and without the instrumentation differs by 192 bytes (compiled with GCC 15.2.0 on Ubuntu 24.04 running on a BananaPi-F3 RISC-V chip). In contrast, the static library generated by compiling PAPI on the same testbench occupies \qty{9.4}{\mega\byte} of disk space. The typical placement of \libraryname{} in a benchmarking experiment is shown in \autoref{fig:bench-diagram}.

\libraryname{} can be used as a single interface to the monotonic system clock as well as the profiling interface offered by \texttt{perf\_event}. Inclusion of both is necessary as \texttt{perf} does not provide access to wall clock times. In case the system has a nanosecond clock, \libraryname{} automatically selects that clock to report walltime, ensuring that the user always has access to the most accurate clock available. This is especially useful when assessing the overhead of the library itself. There is a small constraint over accuracy here - some overhead due to \texttt{perf} is inevitably included in the wallclock time, due to serial execution when the benchmarking harness is orchestrated at runtime. A possible mitigation is collection of multiple measurements, and considering the average value(s).

\libraryname{} has a very low adoption cost. The instrumentation only requires that the \cpp{StartCounters()} and \cpp{StopCounters()} functions of the object be called surrounding the region to be profiled. The actual benchmarking harness can be developed separately, and an example demonstration is included in the code supplied with this manuscript. The library can additionally utilize environment variables to initialize objects at runtime, thereby supporting fileless configurations. The environment variables can either point to a file containing the desired counter configurations, or specify the configuration itself. This allows seamless benchmarking runs without requiring recompilation of the harness to accommodate different counter configurations.

\section{Overhead Analysis\label{sec:overhead}}

\subsection{Overview}
In this section, we first describe the measurement of overhead of \libraryname{} by profiling itself, and show its consistency when profiling kernels with small instruction sizes. Then, we detail experiments on numerical accuracy of instruction counting, as well as the temporal overhead of profiling with \libraryname{}. We also showcase the results of our experiments measuring overheads for multiple kernels with different sizes. We then show results on different computer architectures, which are then discussed in \autoref{sec:architecture}.

The details of our test-benches are as follows.
\begin{description}
    \item[x86] Intel Core Ultra 5 125U processor running at \qty{4.3}{\giga\hertz}, with \qty{112}{\kilo\byte} L1 cache (per core), \qty{2}{\mega\byte} L2 cache (per core), and \qty{12}{\mega\byte} L3 cache (shared).
    \item[RISC-V]  SpacemiT K1 processor running at \qty{1.6}{\giga\hertz}, with \qty{64}{\kilo\byte} L1 cache (per core) and \qty{512}{\kilo\byte} L2 cache (shared per 4 cores).
    \item[ARM] NVIDIA Grace processor running at \qty{3.3}{\giga\hertz}, with \qty{128}{\kilo\byte} L1 cache (per core), \qty{1}{\mega\byte} L2 cache (per core) and \qty{114}{\mega\byte} L3 cache (shared).
\end{description}

Across every architecture, the experimental process is pinned to a single core, which is run at a fixed frequency. This is required in order to get accurate metrics for CPU cycles when profiling is not activated.

\subsection{Self-Overhead \label{sec:self-analysis}}

\begin{figure}
    \centering
    \includegraphics[width=0.5\linewidth]{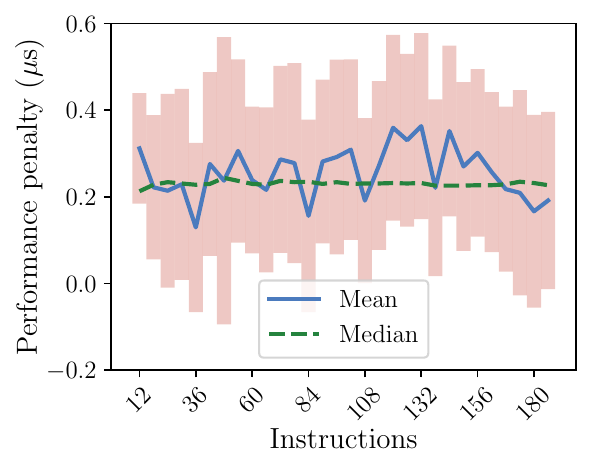}
    \caption{Profiling overhead for the sum kernel (\autoref{lst:sumloop-asm}) of various sizes (measured in number of instructions, plotted on the horizontal axis). The vertical axis shows the temporal overhead in \unit{\micro\second}. The shaded region represents a region 1.5~times the interquartile range, and the mean and median are represented by the solid and dashed lines, respectively.
    \label{fig:kernelsize_penalty}}
\end{figure}

Monitoring kernels introduces extra work with associated instructions, and hence imposes a cost of profiling. In case of instruction and cache counters, this can be mitigated by self-profiling an empty function and offsetting the outputs, but profiling incurs a nontrivial penalty in terms of time. This overhead can be due to many factors, such as the time required for context switching to and away from the profiling, or the time required to read data from the PMU registers. It is not possible to generally obviate this cost, however, it is possible to ensure that it is small enough. In \autoref{fig:kernelsize_penalty}, we check the cost of profiling a kernel (see \autoref{sec:sum-kernel}) of a certain size, and the penalty incurred in such a case.

In order to quantify this penalty, we consider a small kernel, and execute a set of hardware counters large enough to occupy every PMU register concurrently. The reported execution time is not affected by the relevant system calls to transfer data to and from the PMU, so the number of counters chosen is statistically irrelevant. This is because \libraryname{} is able to include and offset that data in its output.

We profile metrics such as hardware instructions, branch instructions, branch misses, CPU cycles, and bus cycles. Each individual experimental condition (\textit{i.e.,} different value of the loop iterations) was investigated \qty{10000} times. In this context, \libraryname{} shows a penalty of about \qty{0.23}{\micro\second} across varying kernel sizes. This finding suggests that the profiling overhead remains consistent and is predictable, even at small kernel sizes.

\begin{listing}
    \scriptsize \centering
    \begin{minted}[autogobble,linenos]{C++}
    void sum(KProfEvent& monitor){
        volatile int sum = 0;
        monitor.StartCounters();
        for(int i = 0; i < 100; i++) sum += i;
        monitor.StopCounters();
    }
    \end{minted}
    \vskip -0.5cm \noindent\textcolor{gray}{\rule{0.9\columnwidth}{0.4pt}}\vskip 0.5cm
    \begin{minipage}[l]{0.64\textwidth}
        \begin{minted}[autogobble,linenos]{asm}
            .sum:
                sub    $0x28,%rsp
                mov    %rdi,0x8(%rsp)
                movl   $0x0,0x1c(%rsp) ; set sum = 0
                call   63d8 ; StartCounters();
                mov    0x8(%rsp),%rdi
                xor    %eax,%eax ; set i = 0
                nopl   (%rax)
            .loop:
                mov    0x1c(%rsp),%edx
                add    %eax,%edx ; sum = sum + i
                add    $0x1,%eax ; i = i + 1
                mov    %edx,0x1c(%rsp)
                cmp    $0x64,%eax ; check if i == 100
                jne    .loop
                add    $0x28,%rsp
                jmp    6850 ; StopCounters();
                nopl   0x0(%rax,%rax,1)
        \end{minted}
        \par \begin{center} (a) \end{center}
    \end{minipage} \hfil
    \begin{minipage}[r]{0.35\textwidth}
        \begin{minted}[autogobble,linenos]{asm}
            .sum
                addi    sp,sp,-32
                sd      ra,24(sp)
                sd      s0,16(sp)
                mv      s0,a0
                sw      zero,12(sp) ; set sum = 0
                call    8adf4 ; StartCounters()
                li      a5,0 ; i = 0
                li      a3,100
            .loop
                lw      a4,12(sp)
                addw    a4,a4,a5 ; sum = sum + i
                sw      a4,12(sp)
                addiw   a5,a5,1  ; i = i + 1
                bne     a5,a3, .loop ; continue if i != 100
                mv      a0,s0
                jal     8b002 ; StopCounters()
                sw      zero,12(sp)
        \end{minted}
        \par \begin{center} (b) \end{center}
    \end{minipage}
    \caption{C++ listing of the example loop calculating the sum of numbers from 1 to 100, and its disassembly in (a) x86 Assembly and (b) RISC-V Assembly.
    \label{lst:sumloop-asm}}
\end{listing}

\begin{figure}
    \begin{subfigure}[c]{0.42\linewidth}
        \centering
        \includegraphics[width=\linewidth]{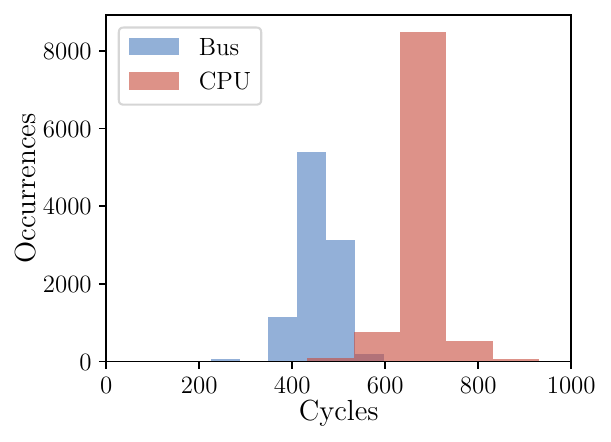}
        \caption{}
        \label{fig:cpu}
    \end{subfigure}%
    \begin{subfigure}[c]{0.57\linewidth}
        \centering
        \includegraphics[width=\linewidth]{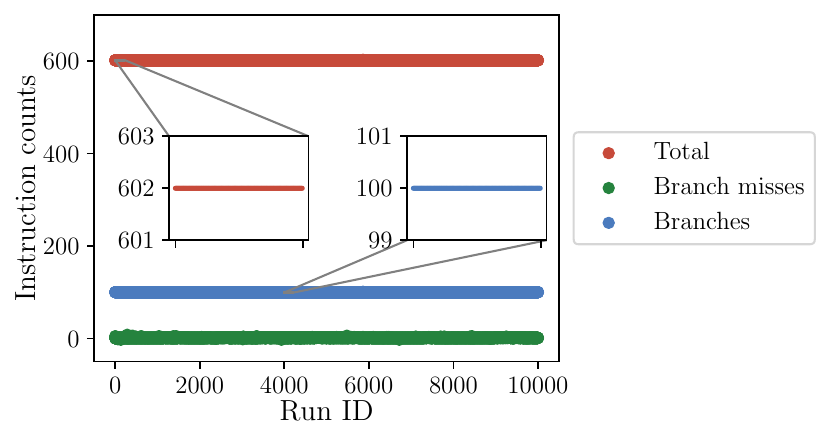}
        \caption{}
        \label{fig:instrs}
    \end{subfigure}
    \caption{Performance-tracking results for the loop shown in \autoref{lst:sumloop-asm} on our x86 testbench. The plot in (a) showcases CPU and bus cycle distributions. The horizontal axis represents the value of cycles observed, and the vertical axis represents the number of observed occurrences. On the other hand, the plot in (b) shows hardware instructions and branch prediction data. Despite the variation in the CPU and Bus cycles, the instruction and branch data is consistent.}

\end{figure}

The accuracy of the instruction counter can be manually verified from the generated assembly. We choose an implementation of a simple serial loop computing the sum of integers from \num{0}-\num{99}, as shown in \autoref{lst:sumloop-asm}. On x86 systems, loop uses 6 instructions per iteration  (L10 - L15, \autoref{lst:sumloop-asm} (a)). Before the loop begins, it must restore the function argument from the stack into \texttt{rdi} (L6), and clear \texttt{eax} (L7), setting \cpp{i=0} before entering the loop. Thus, the complete loop uses \num{602} instructions in total, and \num{100} branch instructions. In case of RISC-V systems, this takes 5 instructions per loop iteration, as the compare-and-jump logic is replaced by a single \texttt{bne} statement (L15, \autoref{lst:sumloop-asm} (b)). The results from profiling this loop are shown in \autoref{fig:cpu} and \autoref{fig:instrs}. The CPU and bus cycles are subject to variation due to microarchitectural features, however, the instruction-counting accuracy of \libraryname{} can be clearly observed from these data. This reflects the consistency of \libraryname{}'s capability of instruction counting and its effectiveness in minimizing self-overhead.

\subsection{Example Kernels\label{sec:example-kernels}}

\begin{figure*}
    \centering
\begin{subfigure}{0.32\linewidth}
    \centering
    \includegraphics[width=\linewidth]{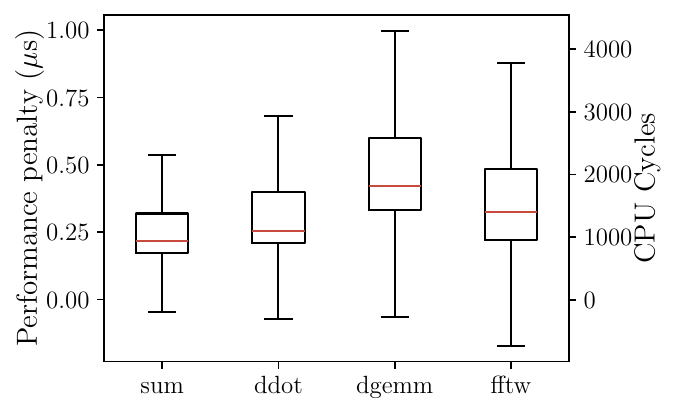}
    \caption{x86 \label{fig:profiling_penalty_x86}}
\end{subfigure}\hfil
\begin{subfigure}{0.32\linewidth}
    \centering
    \includegraphics[width=\linewidth]{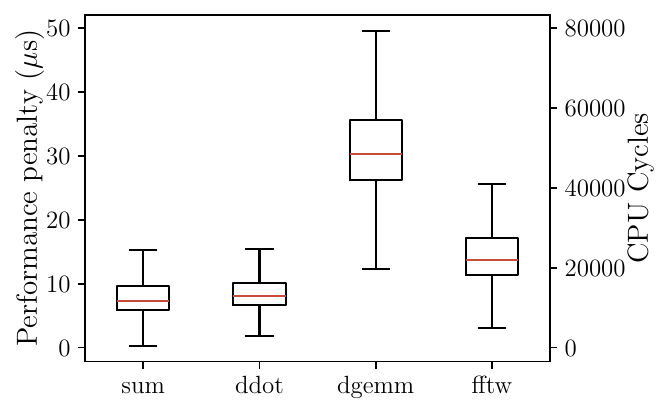}
    \caption{RISC-V \label{fig:profiling_penalty_riscv}}
\end{subfigure}\hfil
\begin{subfigure}{0.32\linewidth}
    \centering
    \centering
    \includegraphics[width=\linewidth]{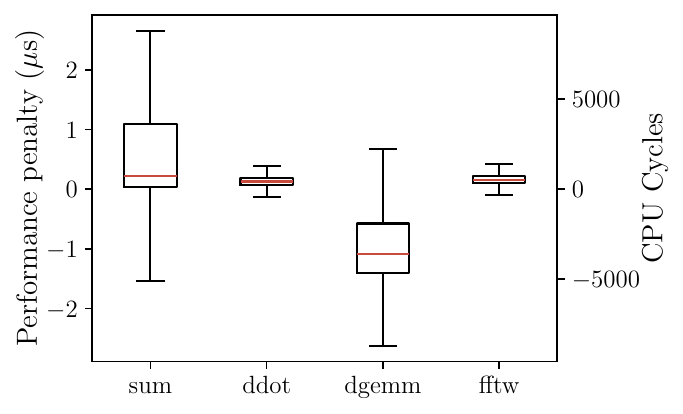}
    \caption{ARM \label{fig:profiling_penalty_arm}}
    \end{subfigure}
    \caption{Profiling overhead for various kernels of varying sizes on different computer architectures. The left vertical axis represents the overhead in terms of absolute time, and the right vertical axis represents CPU cycles.
     \label{fig:profiling_penalty}}
\end{figure*}

All kernels are not created equal, however, and will incur differing costs based on many factors. To assess the overhead in real-world scenarios, we verify \libraryname{} against a number of different kernels: the sum kernel of \autoref{lst:sumloop-asm}, a BLAS dot-product kernel operating on vectors of size 256 (BLIS's DDOT function~\cite{vanzee2015}), a matrix-multiplication kernel operating on dense matrices of size 32$\times$32 (BLIS's DGEMM function), and a Fast Fourier Transform kernel, computing one-dimensional DFT on  (complex double) vectors of size 512 (FFTW \cite{frigo2005}). \autoref{fig:profiling_penalty_x86} showcases the observed profiling overhead for these kernels.

Diverse kernel sizes are chosen in order to demonstrate the effectiveness of \libraryname{} in profiling with low overhead across a varying instruction count. On the x86 architectures, the na\"{i}vely written summation kernel has only 602 instructions, the dot-product kernel has 543 instructions, the matrix multiplication has \num{26259} instructions, and the FFT is the largest, consisting of \num{40296} instructions. Despite the FFT kernel having more instructions, it has better data locality than the matrix multiplication kernel due to its layout, and hence fewer cache misses. While \libraryname{} can mitigate its own overhead, increased cache misses can impact profiling due to core-state overhead and other hardware structures outside the control of the OS, such as branch prefetch buffers or caches (if present). Consequently, while the profiling overhead may vary among different kernels; it is reasonably consistent across multiple executions of the same kernel.

\subsubsection{Summation}
\label{sec:sum-kernel}

We have chosen a na\"{i}ve implementation of a C++ loop that counts up the sum of numbers from 0-99. The code example with the x86 and RISC-V disassembly is shown in \autoref{lst:sumloop-asm}. This example was selected due to its simplicity and minimal instruction size, effectively demonstrating the accuracy of instruction counting (see \autoref{sec:self-analysis}).

All results were created on the testbenches described above. Each plot consists of a single group of counters, and the results were compiled from the output of \num{10000} runs.
The profiling overhead on our RISC-V test bench for this case has a mean overhead of \qty{10.05}{\micro\second}, showcasing the low performance overhead of \libraryname{}, even for small kernel sizes on experimental hardware.

\subsubsection{Dot Product}

The BLAS dot product kernel (the DDOT function in the BLIS framework) was chosen as another example of a widely-used routine to benchmark the profiling overhead of \libraryname{}. The test harness takes two randomly generated dense vectors and computes their inner product. A first warm-up run was discarded from measurements, and the results are shown in \autoref{fig:profiling_penalty}. All plots are achieved by computing the inner product of two vectors of size \num{256}, randomly chosen for \num{10000} repetitions of each measurement. In this case, our RISC-V setup shows a mean slowdown of \qty{10.19}{\micro\second}.

\subsubsection{Matrix Multiplication}

We chose the matrix multiplication kernel (BLIS's DGEMM function) as an implementation of a fairly large kernel, even for modest matrix sizes. The sizes $m,n,k$ of the matrices $A,B,C$ are varied as required, the rest of the parameters are fixed. The matrix $A$ is allocated randomly on each run, while $B$ and $C$ are constant with all elements set to 1.0 and 2.0, respectively. $\alpha$ and $\beta$ are set to $0.707$ each. Each experiment was run for \num{10000} repetitions. Experimental demonstrations of temporal penalties due to profiling are shown in \autoref{fig:profiling_penalty}. Across \num{10000} calls of the DGEMM kernel of size $4096\times4096$, the mean slowdown on our RISC-V testbench was found to be about \qty{36.53}{\micro\second}, which corresponds to about \qty{0.0004}{\percent} of the wall time required to execute the kernel (roughly \qty{9.92}{\second}). This scenario serves as a reasonable stressor of the PMU as the event group uses all the available registers, and the efficiency of \libraryname{} at obtaining profiling data with minimal overhead.

\subsubsection{Fourier Transform}

The Fast Fourier Transform was chosen as one of our test cases due to its fundamental role in applications such as signal and image processing. It is also very performant and proves a good benchmark candidate to test the kernel profiling capabilities of \libraryname{}. In this work, we use the case of 1-dimensional discrete Fourier transform (DFT) as implemented in FFTW3 \cite{frigo2005}.

The harness calculates the DFT of a random vector of size 512. This was chosen as an example of a smaller-sized kernel, in order to investigate the overhead of \libraryname{} for highly optimized kernels with very low execution times. The results of profiling overhead are shown in \autoref{fig:profiling_penalty}. On the RISC-V testbench, profiling with \libraryname{} incurs a median overhead of \qty{12.95}{\micro\second} with an IQR of \qty{6.00}{\micro\second}. In addition, the mean overhead (\qty{14.63}{\micro\second}) is close to the median, suggesting that there are few outliers, and that \libraryname{} has reasonably consistent overhead, even for kernels with larger instruction sizes.

\subsection{Computer Architecture Analysis \label{sec:architecture}}

In order to comprehensively assess the overhead of \libraryname{} -- and showcase its flexibility -- we also study the performance penalty incurred by running the same experiment on hardware of other, non-x86 micro-architecture.  In this work, we focus our efforts on ARM and RISC-V architectures, as examples of commercially available non-x86 and experimental platforms.

We assess the previously introduced benchmarks in the following, and also focus on assessing the profiling overhead stability orthogonally to before, with the GEMM kernel instead of the summation kernel. We choose this kernel, as it is essential for numerous modern workloads, making it a suitable representation of a real-world application, and to give a second view on this stability analysis.

\begin{figure*}
    \centering
\begin{subfigure}{0.3\linewidth}
    \centering
    \includegraphics[width=\linewidth]{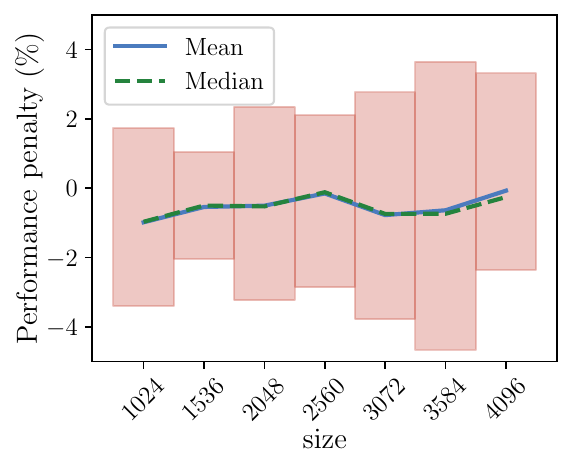}
    \caption{x86 \label{fig:dgemmsize_penalty_x86}}
\end{subfigure}%
\begin{subfigure}{0.3\linewidth}
    \centering
    \includegraphics[width=\linewidth]{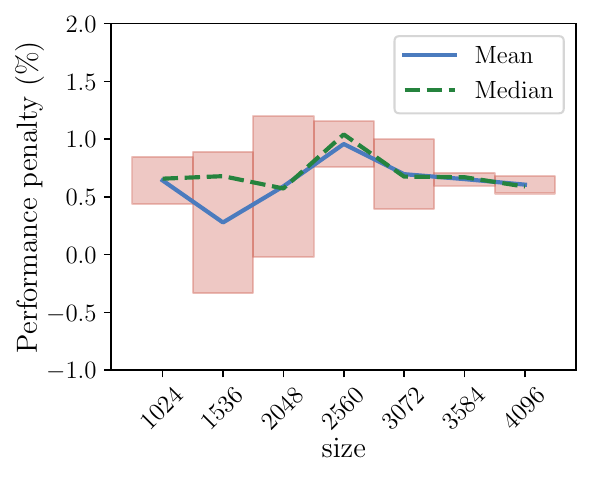}
    \caption{RISC-V \label{fig:dgemmsize_penalty_riscv}}
\end{subfigure}%
\begin{subfigure}{0.3\linewidth}
    \centering
    \centering
    \includegraphics[width=\linewidth]{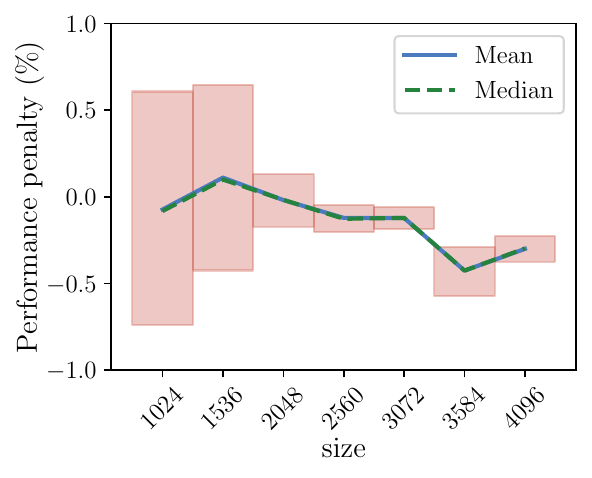}
    \caption{ARM \label{fig:dgemmsize_penalty_arm}}
    \end{subfigure}
    \caption{Profiling overhead for DGEMM kernels of varying sizes on (a) x86, (b) RISC-V, and (c) ARM hardware.
    \label{fig:dgemmsize_penalty}}
\end{figure*}

\subsubsection{RISC-V}

\autoref{fig:dgemmsize_penalty_riscv} shows the result of profiling the BLIS DGEMM kernel on the RISC-V testbench. We see that \libraryname{} is able to keep its overhead between $\pm$\qty{1}{\percent}, showing its utility in microkernel design and low overhead, even on experimental hardware. Due to the slower frequency compared to the x86 and ARM test-benches, we see a higher cost of profiling in terms of absolute values of wall time in \autoref{fig:profiling_penalty_riscv}.

However, the experimental board serving as our RISC-V testbench does not have microarchitectural features such as branch prediction buffers or cache buffers, and is consequently subject to latency due to core-state overhead effects such as memory bandwidth contention. This is reflected in the fact that profiling with \libraryname{} not only has a higher performance penalty in units of absolute time, but also requires more CPU cycles than the other two cases. Nevertheless, this scenario presents an excellent opportunity to highlight the advantages of the profiling approach employed by \libraryname{}, as illustrated by the consistency of the results seen in \autoref{fig:profiling_penalty}.

\subsubsection{ARM}
\autoref{fig:profiling_penalty_arm} demonstrates the profiling of various kernels on the ARM testbench. \libraryname{} shows highly optimized behaviour for kernels utilizing large vectors, \textit{i.e.}, the dot product and Fourier transform. However, the structure of the benchmark leads to negative overheads for DGEMM, pointing to the fact that the instrumentation can alter memory layout of the compiled code, improving cache access patterns, also known as the probe effect. This is the most likely explanation as the entire code is small enough to fit inside the cache.

This is also seen in the performance overhead for DGEMM of various sizes, shown in \autoref{fig:dgemmsize_penalty_arm}. However, the target of $<\qty{1}{\percent}$ overhead for $4096\times 4096$ DGEMM kernels is still achieved in all cases. Hardware optimization included in the Neoverse V2 ARM architecture on this CPU result in very low profiling overheads, and highly consistent runs.

\section{Conclusion \label{sec:conclusion}}

In this work, we present \libraryname{}, a lightweight library for benchmarking performance-critical code, suited especially for hardware-prototype exploration. The library features a simple, minimal API, which is capable of removing its own instrumentation overhead and is instruction-accurate. \libraryname{} is able to access not only named PMU counters, but also internal, vendor-specific event codes. \libraryname{} features a flexible and extensible initialization interface, using either external definition files or environment variables. Benchmarking instrumentation can be mapped to empty functions at compile-time and deployed without performance penalties, enabling a-posteriori benchmarking through pre-loading a measurement library at run-time for on-demand benchmarking in fast-moving prototype environments.

Minimizing overheads and performance penalties in microkernel-benchmarking environments is key for successful development of extreme-performance libraries. As a core design target for \libraryname{}, we assess overheads systematically; across sample kernels and three micro-architectures. \libraryname{} achieves a verifiable sub-1\% profiling overhead, even when profiling large GEMM kernels. This is achieved by a lean, effective implementation which aggressively reduces system calls to streamline counter queries. This can also seen in case of profiled regions with a lower number of instructions, in which case \libraryname{} achieves a steady overhead. Predictability of the behavior is very relevant to assessing performance bottlenecks.

\libraryname{} is well-suited for co-design activities, in which hardware and software libraries are developed simultaneously in tandem -- like those in the DARE project, where \libraryname{} is actively applied. In the future, we plan to further analyze architecture features relating to profiling overhead. The software is released as open-source software under a permissive license.

\begin{credits}
    \subsubsection{\ackname} This work emerged from the DARE SGA1 project, which receives funding from \href{https://www.eurohpc-ju.europa.eu}{EuroHPC JU} under grant agreement No. \href{https://cordis.europa.eu/project/id/101202459}{101202459}. The JU receives support from the European Union's Horizon Europe research and innovation programme and Spain, Germany, Czechia, Italy, Netherlands, Belgium, Finland, Greece, Croatia, Portugal, Poland, Sweden, France and Austria. Views and opinions expressed are however those of the authors only and do not necessarily reflect those of the European Union or of the granting authority. Neither the European Union nor the granting authority can be held responsible for them.
\end{credits}

\bibliographystyle{splncs04}
\bibliography{bibliography}

\end{document}